# Analytical multiparametric mapping with frequency-modulated balanced steady-state free precession

Nils M.J. Plähn[1,2,3], Eva S. Peper[1,2], Matteo Tagliabue[1,2,3], Joseph G. Woods[1,2], Jessica A.M. Bastiaansen[1,2]

[1] Department of Diagnostic, Interventional and Pediatric Radiology (DIPR), Inselspital, Bern University Hospital, University of Bern, Switzerland

[2] Translational Imaging Center (TIC), Swiss Institute for Translational and Entrepreneurial Medicine, Bern, Switzerland

[3]Graduate School for Cellular and Biomedical Sciences (GCB), University of Bern, Bern, Switzerland

**Corresponding author**: Jessica Bastiaansen, Ph.D.

**Email**: jbastiaansen.mri@gmail.com

**Address**: Department of Diagnostic, Interventional and Pediatric Radiology (DIPR), Inselspital, Bern University Hospital, University of Bern, Freiburgstrasse 3, 3010 Bern, Switzerland

# Abstract

**Purpose:** To develop and validate frequency-modulated (FM) balanced steady-state free precession (bSSFP) for $T_1$ and $T_2$ mapping.

**Theory and Methods:** In FM-bSSFP the phase of the radiofrequency (RF) pulse changes quadratically weighted with the FM phase constant $\psi$, enabling sampling of the bSSFP profile without interim steady-state preparations required in phase-cycled bSSFP.

A 3D Cartesian FM-bSSFP sequence was implemented, allowing the data to be divided into sub-volumes approximating a phase-cycled bSSFP acquisition. Numerical simulations validated the signal model and assessed $T_1$ and $T_2$ errors as a function of the FM phase constant. MRI experiments were performed in commercial relaxometry phantoms and in the brain of a healthy volunteer at 3T. The obtained $T_1$ and $T_2$ values were compared to those obtained using phase-cycled bSSFP data acquired in the same session.

**Results:** Numerical simulations showed that for $\psi \leq 0.1°$, FM-bSSFP profiles were well described by the phase-cycled bSSFP model, resulting in accurate $T_1$ and $T_2$ quantification. Typically, $T_1$ and $T_2$ quantification errors were observed for FM phase constants above $\psi=0.1°$. $T_1$ and $T_2$ maps obtained with FM-bSSFP in phantoms demonstrated excellent agreement with reference values ($R^2=0.99$ for $T_2<0.4s$ and $T_1<2s$). Mean absolute relative differences between FM-bSSFP and PC-bSSFP were 1.1% for $T_1$, 2.2% for $T_2$, and 0.54% for $M_0$ using a spatial tolerance of ±1.5 mm

**Conclusion:** FM-bSSFP enables analytical multiparametric mapping using the conventional phase-cycled bSSFP signal model, provided that the frequency modulation is sufficiently slow

# 1 Introduction

Several approaches have been developed for simultaneous quantitative mapping of relaxation parameters, including MR fingerprinting[1], magnetization preparation-based techniques[2–5], and phase-cycled balanced steady-state free precession (bSSFP)[6–8]. Balanced SSFP is characterized by a high signal-to-noise ratio (SNR) per unit time and intrinsic $T_2/T_1$ contrast[9]. Although its sensitivity to off-resonance can result in banding artifacts, it also provides a mechanism for encoding quantitative information about underlying tissue properties. Sampling the bSSFP frequency response enables both banding artifact mitigation[10,11] and quantitative mapping of relaxation times[6–8,12–17] proton density[8], off-resonance[6–8,15], magnetic susceptibility[15], electrical properties[18], and fat fraction[19,20]. Recently its application for brain tissue characterization in multiple sclerosis was demonstrated[21].

Two approaches have been proposed to sample the bSSFP frequency response, namely phase cycling and frequency modulation (FM)[10,22]. In phase-cycled bSSFP (PC-bSSFP), multiple acquisitions are performed, each with a different but constant radiofrequency (RF) phase increment ($\Delta\varphi$). Each acquisition is preceded by a magnetization preparation module to establish the corresponding steady state. In FM-bSSFP, the RF phase evolves quadratically, resulting in a linearly varying RF phase increment. At sufficiently low modulation rates, the magnetization evolves through a series of quasi-steady states, enabling continuous sampling of the bSSFP frequency response without intermediate steady-state preparations[22,23].

FM-bSSFP has previously been investigated for banding artifact mitigation in combination with radial sampling and subspace reconstruction[22,24]. Its potential for simultaneous $T_1$ and $T_2$ mapping has also been demonstrated using simulation-based parameter estimation[25,26]. However, the conditions under which established analytical quantification methods developed for PC-bSSFP can be applied to continuously frequency-modulated acquisitions remain insufficiently characterized.

An important consideration for quantitative mapping with FM-bSSFP is the preservation of the underlying bSSFP signal profile. Increasing the modulation rate can introduce deviations from the conventional steady-state signal response, resulting in asymmetric signal profiles[22,23]. While bSSFP profile asymmetries can encode information about tissue composition[19,27–29], asymmetries introduced by the acquisition itself may confound quantitative parameter estimation. Furthermore, as the RF phase increment varies continuously during k-space acquisition, each reconstructed volume contains data acquired over a range of RF phase increments, requiring an approximation to represent a single point on the bSSFP signal profile.

This study aimed to establish under which conditions the conventional PC-bSSFP signal model can be applied to analytical multiparametric mapping with FM-bSSFP. Numerical simulations were performed to characterize the influence of the FM phase constant on the bSSFP signal profile and the resulting $T_1$ and $T_2$ quantification errors. A three-dimensional Cartesian FM-bSSFP acquisition was implemented to facilitate a direct comparison with conventional PC-bSSFP using an analytical quantification framework[8]. The approach was evaluated in a standardized relaxometry phantom[30] and in the human brain at 3 T.

# 2 Theory

## ***RF phase evolution in PC-bSSFP and FM-bSSFP***

In bSSFP, RF excitation pulses are applied at regular intervals (TR), with all gradient moments balanced over each TR. In PC-bSSFP, the RF phase evolves linearly with successive excitations, with a constant RF phase increment $\Delta\varphi_j$ for each acquisition $j$ (Fig. 1A). The RF phases can be defined as

$$\varphi_k = \varphi_0 + k \cdot \Delta\varphi_j \,, \;\; \Delta\varphi_j = \frac{2\,\pi}{N_{PC}} \cdot (j - 1) \;\; [\text{Eq. 1}]$$

Here, $\varphi_k$ denotes the phase of the $k^{\text{th}}$ RF excitation pulse, $\varphi_0$ the initial RF phase, and $N_{PC}$ the number of uniformly distributed RF phase increments. Each acquisition is preceded by a series of RF excitation pulses to establish the steady state.

In FM-bSSFP, the RF phase evolves quadratically with successive excitations (Fig. 1B).

$$\varphi_k = \varphi_0 + k \cdot \Delta\varphi + k^2 \frac{\psi}{2} \qquad [\text{Eq. 2}]$$

Here, $\psi$ denotes the FM phase constant, which determines the change in RF phase increment between successive RF excitations. Consequently, the RF phase increment evolves linearly throughout the acquisition, with $\Delta\varphi$ determining the initial offset of the frequency sweep [22].

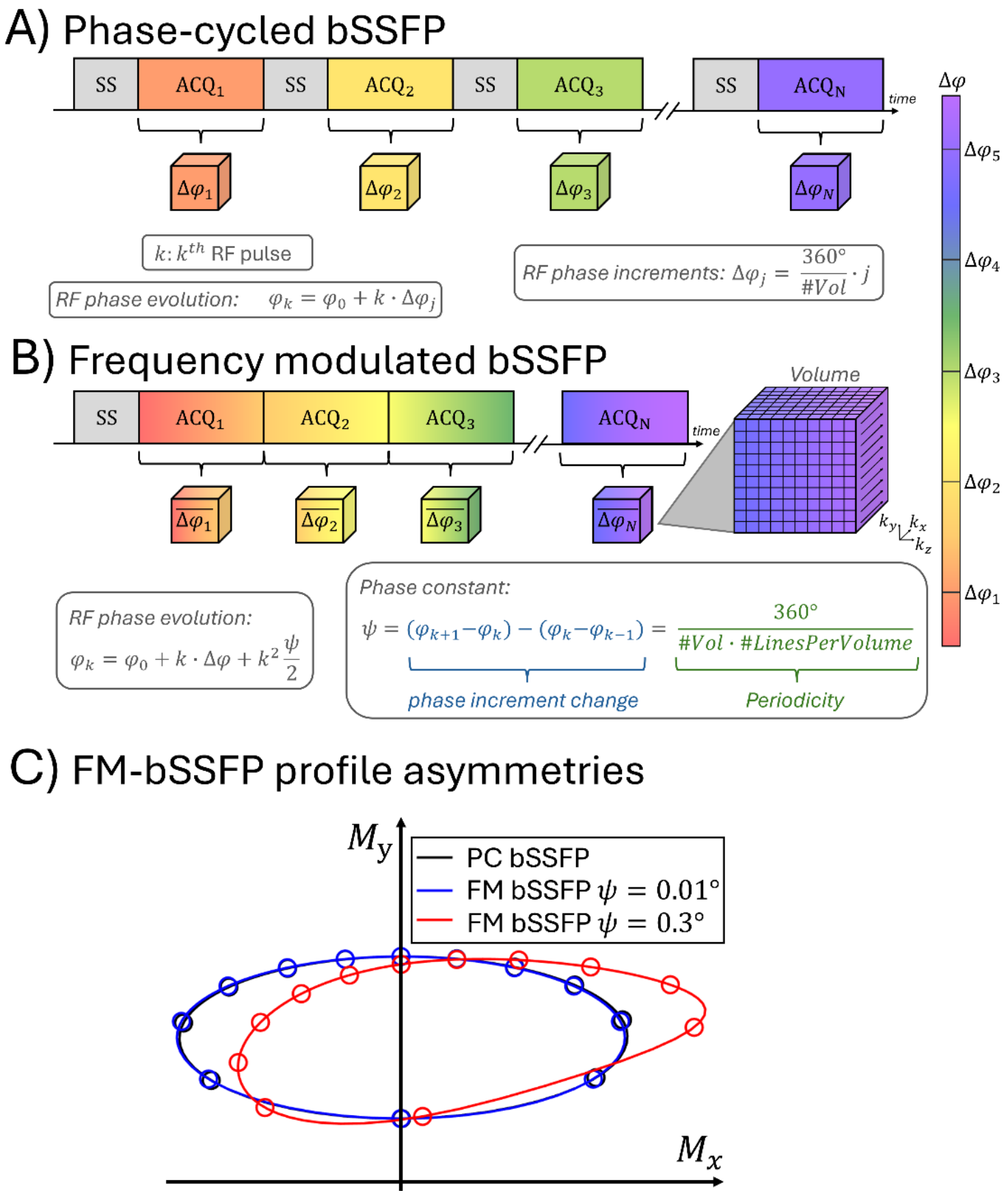

*Figure 1. A diagram illustrating the difference between a phase-cycled and a frequency-modulated bSSFP sequence. A) In a phase-cycled bSSFP sequence each individual bSSFP acquisition, or image volume ($ACQ_j$) corresponds to an RF phase increment ($\Delta\varphi_j$). Each acquisition is preceded by a magnetization preparation module to achieve magnetization steady state (grey blocks indicated with SS). B) In a frequency-modulated bSSFP sequence, the RF phase increment follows a linear evolution, according to Eq.[2], which is visualized as a continuous color gradient.*

*Therefore, each image volume approximates a specific RF phase increment $\Delta\varphi_j$ with $\overline{\Delta\varphi_j}$, without requiring magnetization steady-state preparation modules.*

*C) bSSFP profiles (red, blue) obtained via Bloch simulations using different FM phase constants $\psi$. While lower values of $\psi$ agree well with the corresponding phase-cycled bSSFP profile (black),*

*higher values of $\psi$ introduce asymmetries and the FM profile deviates increasingly from the phase cycled bSSFP profile.*

### *Steady-state bSSFP signal model*

The complex steady-state bSSFP signal as a function of the RF phase increment $\Delta\varphi$ can be expressed as[10,27,31,32]

$$m_+(\Delta\varphi) = P_0 \frac{1 - E_2 \mathrm{e}^{\mathrm{i}(\Delta\varphi - \theta)}}{1 - q\cos(\Delta\varphi - \theta)} \qquad , \qquad [\text{Eq. 3}]$$

where

$$P_0 = \mathrm{e}^{\mathrm{i}\phi} \frac{K M_0 (1 - E_1)\sin(\alpha)}{1 - E_1 {E_2}^2 + \left({E_2}^2 - E_1\right)\cos(\alpha)} \mathrm{e}^{\mathrm{i}\frac{TE}{TR}\theta} \, \mathrm{e}^{-\frac{TE}{T_2}}$$

and

$$q = \frac{(1 - E_1) E_2 \, (\cos(\alpha) + 1)}{1 - E_1 {E_2}^2 + \left({E_2}^2 - E_1\right)\cos(\alpha)}$$

Here, $E_i = \exp\left(\frac{-TR}{T_i}\right)$, where $T_1$ and $T_2$ denote the longitudinal and transverse relaxation times, respectively. $TE$ denotes the echo time, $\alpha$ the RF excitation angle, and $M_0$ the equilibrium magnetization. The phase accumulated during each $TR$ is given by $\theta = 2\pi\Delta f \cdot TR$, where $\Delta f$ denotes the local off-resonance frequency[27,31]. The phase offset $\phi$ accounts for contributions from receive coil sensitivities, receiver phase offsets, and signal processing[27], whereas $K$ represents the coil sensitivities magnitude.

Eq. [3] forms the basis of several approaches for quantitative parameter estimation from PC-bSSFP data[6–8]. In this work, the analytical ORACLE framework was used to estimate $T_1$, $T_2$, and $M_0$ [8].

### *Obtaining a bSSFP signal profile from a FM-bSSFP acquisition:*

In PC-bSSFP, each acquired k-space volume corresponds to a single RF phase increment. In FM-bSSFP, however, the RF phase increment varies continuously throughout k-space acquisition. To apply the conventional steady-state signal model described in Eq. [3], the continuously acquired data are divided into $N_{PC}$ consecutive volumes, each approximating a distinct effective RF phase increment ($\overline{\Delta\varphi}$).

For a complete sampling of one period of the bSSFP frequency response, the RF phase increment must span $2\pi$ radians. For a fully sampled 3D Cartesian acquisition with $N_y$ and $N_z$ phase-encoding steps, the FM phase constant is therefore given by

$$\psi = \frac{2\pi}{N_y \cdot N_z \cdot N_{\mathrm{PC}}} . \quad [\mathrm{Eq.\,4}]$$

Equation [4] illustrates that increasing the number of phase-encoding steps or reconstructed volumes decreases the FM phase constant $\psi$. However, the range of RF phase increments sampled within each individual volume is given by

$$\Delta\varphi_{\mathrm{volume}} = N_y N_z \psi = \frac{2\pi}{N_{\mathrm{PC}}}. \quad [\mathrm{Eq.\,5}]$$

Consequently, for a fixed number of reconstructed volumes, the range of RF phase increments sampled within each volume is independent of the acquisition matrix size. For example, with 12 reconstructed volumes, each volume spans an RF phase-increment interval of 30° (Fig. 1).

Two effects may therefore influence quantitative parameter estimation. First, increasing $\psi$ may introduce deviations from the conventional steady-state signal response[22,23]. Second, the variation in RF phase increment within each volume may introduce spatially dependent signal modulation through k-space weighting.

### *Analytical parameter estimation*

Quantitative parameter estimation was performed using Off-Resonant-encoded Analytical parameter quantification using Complex Linearized Equations (ORACLE)[8]. The same analytical framework was applied to PC-bSSFP and FM-bSSFP data. This framework quantifies $(T_1, T_2, M_0)$ from the complex bSSFP profile by expressing the bSSFP profile in terms of its discrete Fourier modes. The bSSFP profile $m_k(\varphi_k)$ across the phase-cycled acquisitions is transformed into mode coefficients

$$c_n = \sum_{k=1}^{N_{\mathrm{PC}}} m_+(\varphi_k) e^{in\varphi_k} \; [5]$$

Here, $c_n$ denotes the $n^{\mathrm{th}}$ Fourier mode of the bSSFP signal profile. The three modes $c_{-1}$, $c_0$, and $c_1$, together with the acquisition parameters $TR$ and $\alpha$, were used to estimate $T_1$, $T_2$, and $M_0$ using the analytical ORACLE solution functions[8] which is straightforward to use and can be found on our GITHUB (https://github.com/QIS-MRI/ORACLE).

# 3. Methods:

## ***3.1. Numerical simulations***

Bloch simulations were performed to investigate the influence of the FM phase constant $\psi$ on the bSSFP signal profile and the resulting $T_1$ and $T_2$ quantification errors. Different sets of numerical simulations were performed to 1) visualize the effect of $\psi$ on the shape of the FM-bSSFP profile, 2) test the effect of $\psi$ on the profile errors with respect to the phase-cycled bSSFP profile, 3) test the $T_1$ and $T_2$ quantification error as function of $\psi$ .

Simulations were performed assuming instantaneous RF excitation pulses, a flip angle of 20°, and TR = 5 ms. $T_1$ and the relaxation time ratio $\Lambda = T_1/T_2$ were varied between 0.1 and 2 s and between 2 and 40, respectively, using 50 equally spaced values for each parameter. The FM phase constant $\psi$ was varied between 0° and 1°. For $\psi$, 20 exponential-distant steps were used. Each simulated signal profile consisted of 80 RF phase increments, with 8000 preparation pulses applied before each simulated data point. In total a set of profiles of $N_{T_1} \times N_{T_2} \times N_\psi = 50 \times 50 \times 20$ was simulated.

FM-bSSFP signal profiles were compared with the corresponding PC-bSSFP profiles ($\psi = 0°$). To be off-resonant independent, the absolute values of the bSSFP modes with mode numbers [-2,2] were used and compared to the $\psi = 0°$ profile modes to determine the FM profile deviations.[6,8] This is done because the absolute values of the bSSFP modes are off-resonance independent, in contrast to the effective $\varphi$ starting point of the FM-profile sampling.

$T_1$ and $T_2$ were subsequently estimated using ORACLE[8], and relative quantification errors were calculated with respect to the input relaxation times. For each $\psi$, the mean and maximum errors were determined across all 2500 combinations of $T_1$ and $\Lambda$.

The dependence of the profile and relaxation time quantification errors on $T_1$ and $\Lambda$ was additionally visualized using contour plots for $\psi$=0.03°, $\psi$=0.11° and $\psi$=1°.

### *3.2. MRI data acquisition*

All MRI experiments were performed on a 3 T MRI system (MAGNETOM Prisma, Siemens Healthineers, Forchheim, Germany) using a 20-channel head/neck coil. Both PC-bSSFP and FM-bSSFP sequences were implemented using Pulseq[33]. For PC-bSSFP, 12 fully sampled 3D Cartesian volumes ($N_{\mathrm{PC}} = 12$) were acquired with uniformly distributed RF phase increments ranging from 0° to 330° in steps of 30°. For FM-bSSFP, data were acquired continuously using a quadratic RF phase evolution (Eq. [2]) and linear Cartesian k-space ordering. The acquired data were divided into 12 consecutive volumes, each spanning an RF phase-increment interval of 30° (Fig. 1B). Imaging was performed in a standardized relaxometry phantom (136 Mini System Phantom, CaliberMRI, Boulder, CO, USA)[30] and in the brains of three healthy volunteers. All volunteers provided written informed consent prior to participation.

Acquisition parameters were identical for phantom and in vivo experiments, with a flip angle of 20°, TR = 5 ms, an isotropic spatial resolution of 1.5 mm, and an acquisition matrix of 172 × 140 × 120. For FM-bSSFP, the corresponding FM phase constant was $\psi$ = 0.0018° (Eq. [4]). For PC-bSSFP, 2000 preparation RF pulses were applied before each volume, whereas FM-bSSFP required a single preparation module of 2,000 RF pulses before continuous data acquisition. Total in vivo acquisition times were 18 min 45 s and 16 min 55 s for PC-bSSFP and FM-bSSFP, respectively.

### *3.3. Image reconstruction and quantitative analysis*

PC-bSSFP and FM-bSSFP data were reconstructed using an identical processing pipeline. For all acquisition volumes, first a Fourier transform of the raw-data into the bSSFP mode space was performed.[6,8] Thus the $N_{\mathrm{PC}}$ data volumes are summarized as three volumes corresponding to the bSSFP modes $\{c_{-1}, c_0, c_1\}$ in k-space. Subsequently the k-spaces are brought into image space using a 3D FFT. Then the coils were combined by an absolute sum of squares over the coil dimension and taking the square-root at the end. Thus, for each image voxel, the corresponding bSSFP modes were used as input to the ORACLE framework for parameter quantification. $T_1$, $T_2$, $\Lambda = \frac{T_1}{T_2}$ and PD were quantified using the analytical ORACLE solution functions. No $B_1^{\pm}$ corrections were performed for the comparison between phase-cycled and FM-bSSFP.

For the phantom experiment additionally: Regions of interest (ROIs) were manually defined for each $T_1$ and $T_2$ compartment in the phantom.[30] For each ROI the coefficient of variation (CV) was computed and compared to the reference values provided by the phantom specifications[40]. Additionally, the coefficient of determination ($R^2$) was calculated for each method. Quantitative analyses were restricted to reference relaxation times of $T_1 < 2$ s and $T_2 < 0.4$ s, corresponding to the range investigated for reliable parameter estimation using ORACLE. For in-vivo comparison between maps obtained with phase-cycled and FM-bSSFP, the mean relative errors of brain T1, T2, M0 and T1/T2 were calculated, while the minimal value within a $\pm 1.5$mm tolerance was used to account for inter-scan motion.

Relative differences between FM-bSSFP and PC-bSSFP maps were computed voxel-wise as $2|\frac{x_{\mathrm{FM}} - x_{\mathrm{PC}}}{x_{\mathrm{FM}} + x_{\mathrm{PC}}}|$ within a brain mask and subsequently averaged across all voxels. This normalization reduces sensitivity to absolute scaling differences and highlights relative agreement between the methods.

# RESULTS:

## *Simulations:*

At low FM phase constants, the simulated FM-bSSFP signal profiles closely approximated the conventional PC-bSSFP signal profiles, preserving their characteristic elliptical shape (Supporting Information Fig. S1A). Increasing $\psi$ resulted in progressively larger deviations from the PC-bSSFP signal response. For $\psi \leq 0.1°$, the mean normalized profile error and mean relative $T_1$ and $T_2$ quantification errors remained below 1% across the investigated parameter combinations (Supporting Information Fig. S1B–D).

The magnitude of these errors depended on both $T_1$ and the relaxation time ratio $\Lambda$ (Fig. 2). At $\psi = 0.03°$, relative quantification errors remained below 0.1% for most investigated parameter combinations (Fig. 2D,G). At $\psi = 0.11°$, errors increased, particularly for longer $T_1$ values (Fig. 2E,H). At $\psi = 1°$, relative quantification errors exceeded 10% across a substantial portion of the investigated parameter space (Fig. 2F,I). The dependence of the quantification errors on $\Lambda$ differed between $T_1$ and $T_2$.

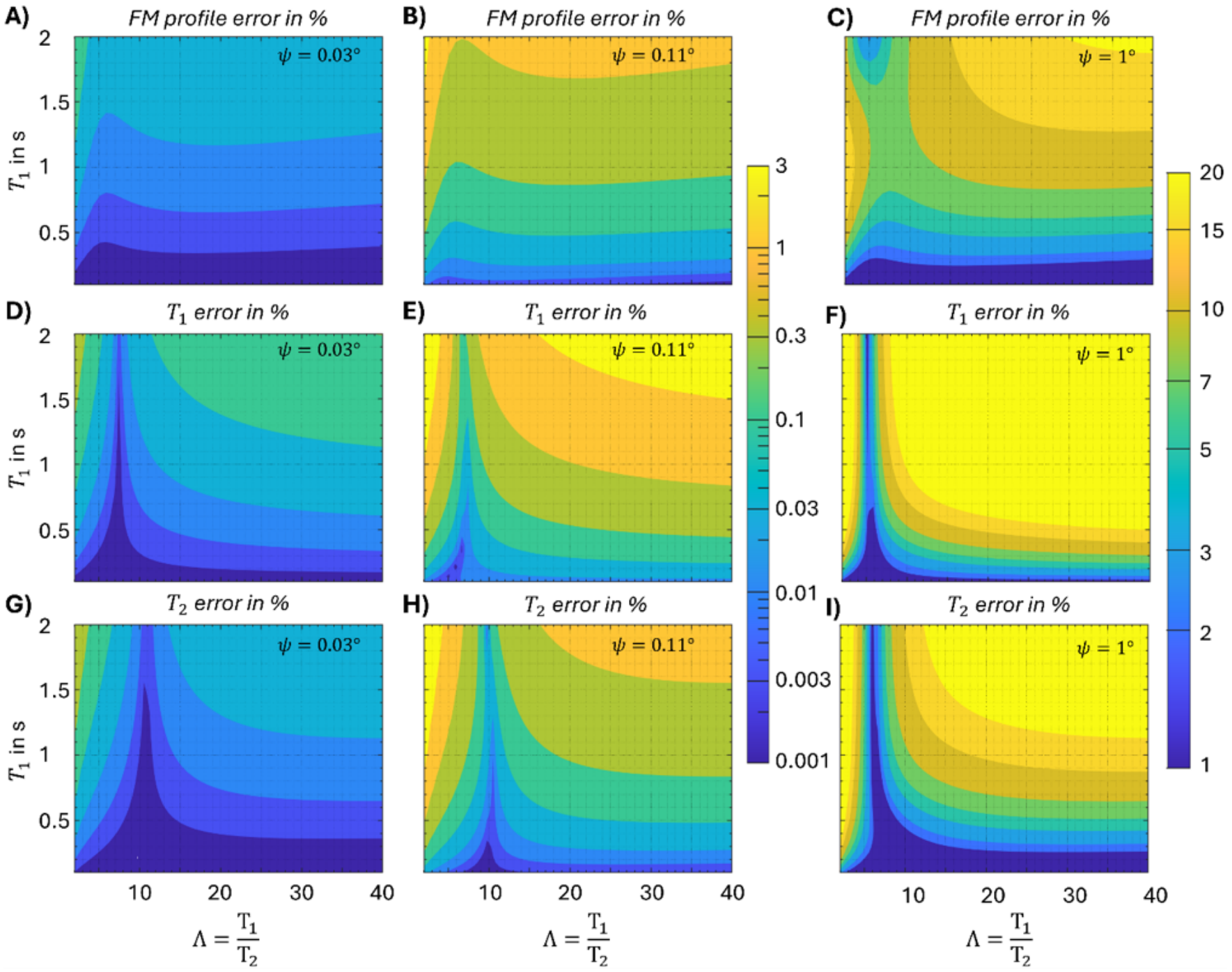

*Figure 2. Effect of the FM phase constant $\psi$ on the bSSFP signal profile and relaxation time quantification. Relative errors in the FM-bSSFP signal profile compared with PC-bSSFP (A–C), $T_1$ quantification (D–F), and $T_2$ quantification (G–I) are shown as a function of $T_1$ and the relaxation time ratio $\Lambda = T_1/T_2$ for $\psi = 0.03°$, $0.11°$, and $1°$. Note the different color scales used for the largest FM phase constant.*

### *Phantom experiments:*

FM-bSSFP-derived $T_1$ and $T_2$ maps of the standardized relaxometry phantom are shown in Fig. 3A and C, respectively. The estimated relaxation times were strongly correlated with the nominal reference values, with coefficients of determination of $R^2 = 0.99$ for both $T_1$ and $T_2$ within the investigated ranges of $T_1 < 2$ s and $T_2 < 0.4$ s (Fig. 3B,D). The mean coefficients of variation were 4.2% for $T_1$ and 4.9% for $T_2$. Larger deviations from the nominal reference values were observed at longer relaxation times.

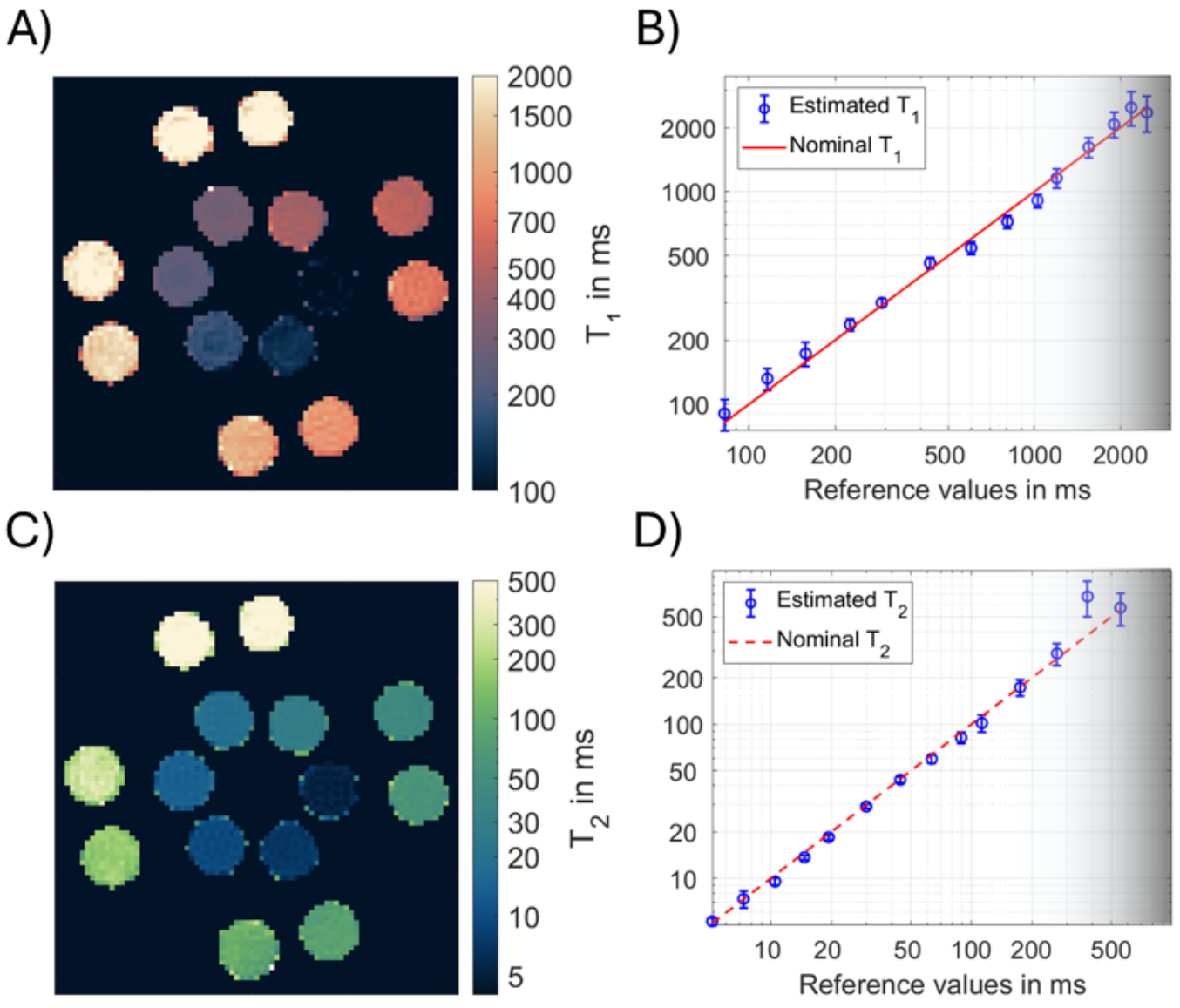

*Figure 3. Quantitative $T_1$ (A) and $T_2$ (C) maps obtained using FM-bSSFP in a standardized relaxometry phantom. Estimated $T_1$ (B) and $T_2$ (D) values are plotted against the nominal reference values. Blue circles and error bars represent the mean and standard deviation within each phantom compartment, respectively. Red lines indicate the line of identity.*

### *Volunteer experiments:*

Representative $T_1$, $T_2$, $M_0$, and $T_1/T_2$ maps obtained using FM-bSSFP and PC-bSSFP are shown in Figures 4 and 5 for all three volunteers. Additional anatomical orientations are provided in Supporting Information Figures S2–S4. Both acquisition strategies yielded similar anatomical contrast and spatial distributions of the estimated parameters.

Across the three volunteers, the mean absolute relative differences between FM-bSSFP and PC-bSSFP were 1.1% for $T_1$, 2.2% for $T_2$, 0.54% for $M_0$, and 1.5% for $T_1/T_2$ when applying the spatial tolerance of ±1.5 mm. Differences were spatially heterogeneous and were particularly apparent near tissue interfaces and the ventricular system (Figs. 4,5).

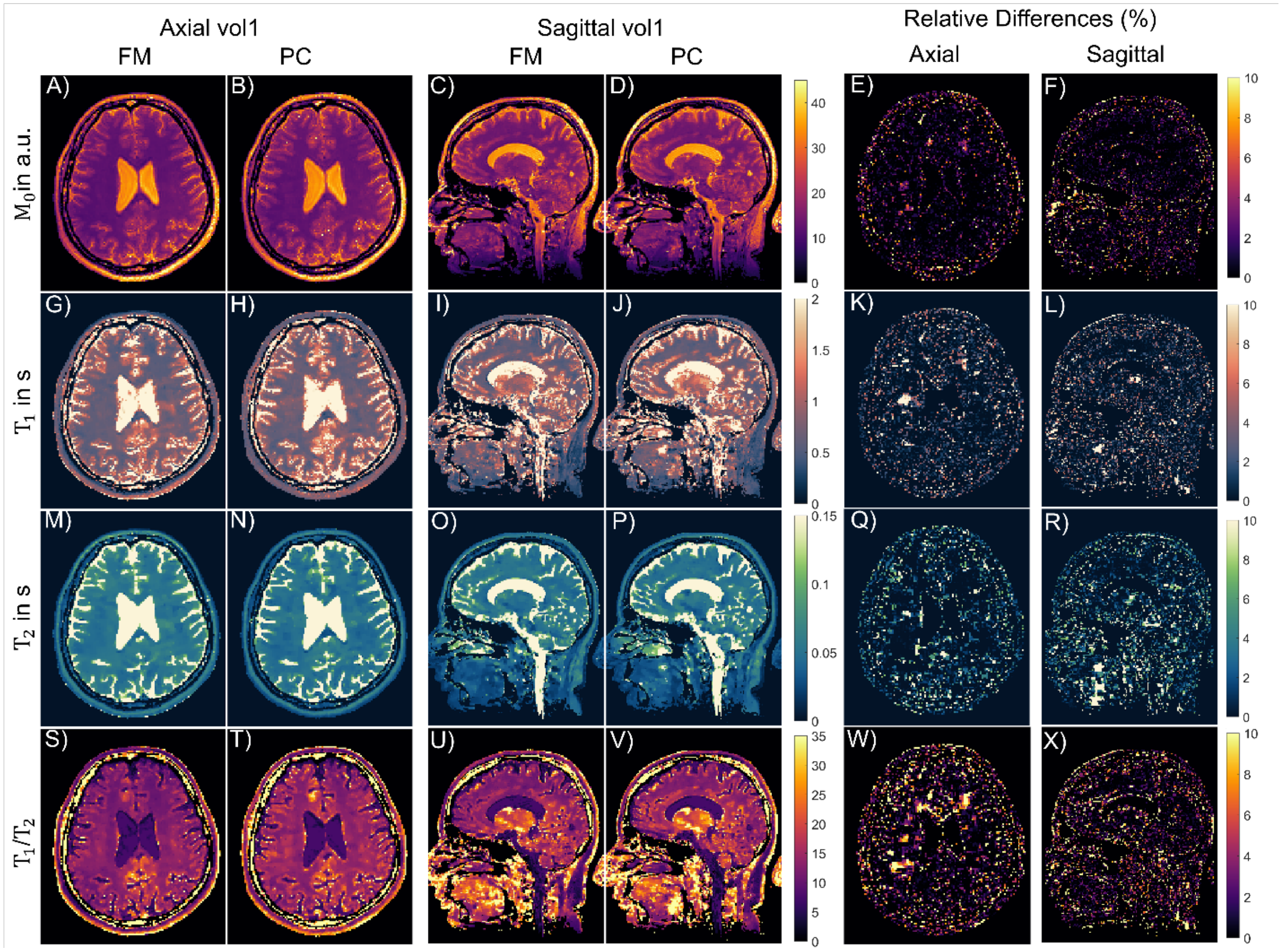

*Figure 4. Comparison of quantitative maps obtained using FM-bSSFP and PC-bSSFP in volunteer 1. Axial and sagittal views are shown for $M_0$ (A–F), $T_1$ (G–L), $T_2$ (M–R), and $T_1/T_2$ (S–X). The two rightmost columns show the corresponding absolute relative differences between acquisition strategies, expressed as percentages.*

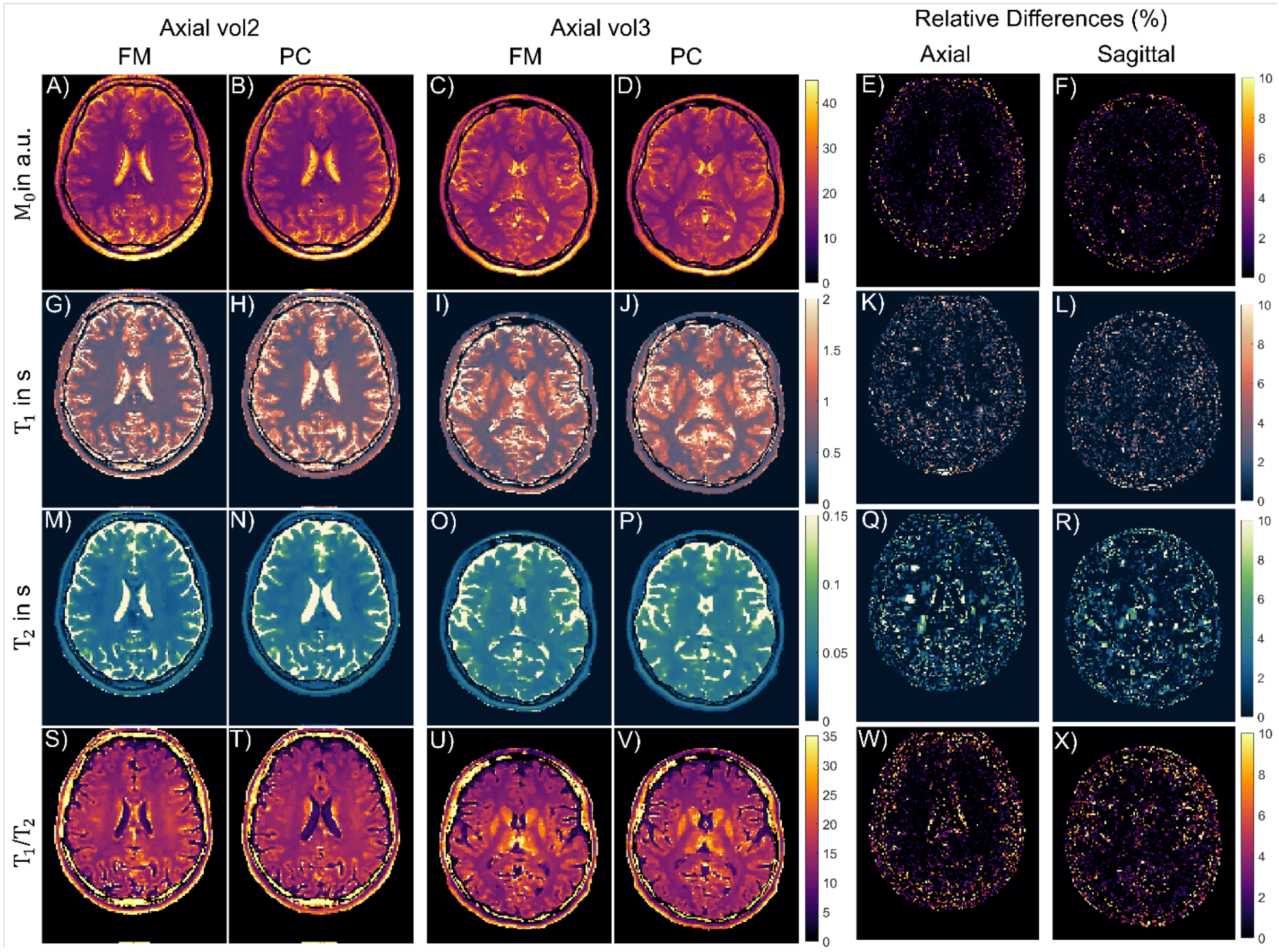

*Figure 5. Comparison of quantitative maps obtained using FM-bSSFP and PC-bSSFP in volunteers 2 and 3. Axial views are shown for $M_0$ (A–F), $T_1$ (G–L), $T_2$ (M–R), and $T_1/T_2$ (S–X). The two rightmost columns show the corresponding absolute relative differences between acquisition strategies, expressed as percentages.*

# DISCUSSION:

This study demonstrated the feasibility of analytical multiparametric mapping using FM-bSSFP. Numerical simulations characterized the influence of the FM phase constant on the bSSFP signal profile and the resulting relaxation time estimates. Phantom experiments demonstrated a strong correlation between FM-bSSFP-derived relaxation times and nominal reference values, while in vivo experiments demonstrated the feasibility of obtaining $T_1$, $T_2$, and $M_0$ maps from continuously frequency-modulated acquisitions using an established analytical framework for PC-bSSFP.

Previous studies have demonstrated the potential of FM-bSSFP for banding artifact mitigation and simultaneous $T_1$ and $T_2$ mapping using radial sampling, subspace reconstruction, and simulation-based parameter estimationn [22,24] [25,34]. In particular, Roeloffs et al. [34] investigated the increased sensitivity to relaxation parameters associated with higher modulation rates. The present work investigates a complementary modulation regime in which the conventional steady-state bSSFP signal model remains applicable. Preserving the characteristic bSSFP signal response enables analytical parameter estimation using existing PC-bSSFP quantification frameworks without requiring an FM-specific signal dictionary.

Numerical simulations demonstrated that deviations from the conventional bSSFP signal profile increased with the FM phase constant $\psi$ and depended on the underlying relaxation times. For $\psi \leq 0.1°$, mean relative $T_1$ and $T_2$ quantification errors remained below 1% across the investigated parameter combinations. This dependence on relaxation properties indicates that the choice of modulation rate should account for the expected tissue characteristics and the required quantitative accuracy. This consideration becomes particularly relevant when investigating tissues with intrinsically asymmetric bSSFP profiles, where modulation-induced asymmetries may interfere with the interpretation of tissue-specific signal characteristics[19,27,28].

The applicability of the conventional bSSFP signal model also depends on how the continuously acquired data are distributed across k-space. In the present implementation, the large number of phase-encoding steps resulted in a small FM phase constant ($\psi = 0.0018°$). Nevertheless, each of the 12 reconstructed volumes spanned an RF phase-increment interval of 30°. Consequently, different spatial frequencies were acquired at different positions along the bSSFP signal profile, potentially introducing spatially dependent signal weighting. The resulting deviations from conventional phase cycling may depend on the k-space ordering, the number of reconstructed volumes, and the underlying tissue properties. These effects warrant further investigation, particularly for accelerated acquisitions.

The phantom experiments demonstrated a strong correlation between estimated and nominal relaxation times within the investigated ranges. In vivo, FM-bSSFP and PC-bSSFP yielded similar spatial distributions of the estimated parameters, although differences were observed particularly near tissue interfaces and the ventricular system. These differences may originate from several sources, including inter-scan motion, partial volume effects, and the continuous variation of the RF phase increment during k-space acquisition. Such effects may also contribute to the larger differences observed in vivo compared with the idealized numerical simulations.

The dependence of $\psi$ on the total number of acquired k-space lines also has implications for accelerated and two-dimensional acquisitions. For example, maintaining $\psi \leq 0.1°$ requires at least 3600 readouts, corresponding to 300 phase-encoding steps per volume for 12 effective phase increments. For a 2D acquisition with TR = 4 ms and a steady-state preparation duration of 1.33 s per acquisition[13,16], the theoretical acquisition time would decrease from approximately 30 s for PC-bSSFP to 16 s for FM-bSSFP. This illustrates the potential of frequency modulation for acquisitions in which repeated steady-state preparations constitute a substantial fraction of the total scan time. The resulting acquisition time reduction depends on the relative contribution of magnetization preparation to the total acquisition time and may be diminished by established steady-state catalyzation strategies[35–38].

Several limitations should be acknowledged. The in vivo experiments were performed in three healthy volunteers, and the quantitative comparison incorporated a spatial tolerance of ±1.5 mm, which may underestimate voxel-wise differences between acquisitions. Furthermore, the absence of $B_1^+$ and $B_1^-$ corrections limits the interpretation of $M_0$ as a quantitative measure of proton density. Although the ORACLE framework has previously been evaluated against independent reference methods[8], the present in vivo comparison was restricted to PC-bSSFP. Further validation is therefore required to establish the accuracy and reproducibility of FM-bSSFP-derived parameters across different tissues and acquisition conditions.

The fully sampled Cartesian implementation used in this study was selected to facilitate a direct comparison with conventional phase cycling. The continuous sampling of the bSSFP frequency response in FM-bSSFP may be particularly advantageous when combined with non-Cartesian sampling strategies[17,24]. Recent advances in 3D radial trajectory design have demonstrated the importance of phase consistency and trajectory fidelity for quantitative MRI[17,39]. Moreover, free-running radial acquisitions have enabled retrospective motion resolution and quantitative imaging of moving organs[40–42]. The successful application of FM-bSSFP depends on the selection of the FM phase constant $\psi$. Combining frequency modulation with dedicated acquisition strategies may provide opportunities for flexible k-space sampling, accelerated multiparametric mapping, and motion-resolved quantitative MRI. Future work should investigate the interplay between frequency modulation, k-space trajectory design, undersampling, and parameter estimation accuracy.

# CONCLUSION:

Frequency-modulated bSSFP enables analytical multiparametric mapping using the conventional phase-cycled bSSFP signal model under appropriate modulation conditions. The dependence of relaxation time quantification on the modulation rate was characterized numerically, and the feasibility of the approach was demonstrated in phantom and in vivo brain experiments at 3 T. These findings provide a basis for extending analytical bSSFP-based quantitative mapping to continuous acquisition strategies.

# ACKNOWLEDGEMENT:

This study was supported by funding received from the Swiss National Science Foundation, grant #PCEFP2_194296.

# Data availability statement:

The volunteer data set is available for download in the following public Zenodo repository: https://zenodo.org/records/16903562. The simulation and Pulseq codes are available on our GitHub page: https://github.com/QIS-MRI/FM-bSSFP

# Supporting Information

**Supporting Information Figure S1.** Contains the results of the numerical simulation described in section 3.1. where the profile, T1 and T2 errors are plotted as a function of $\psi$.

**Supporting Information Figure S2.** Contains the quantitative maps T1, T2, M0 and T1/T2 of the in-vivo experiment for volunteer 1 along the coronal direction.

**Supporting Information Figure S3.** Contains the quantitative maps T1, T2, M0 and T1/T2 of the in-vivo experiment for volunteer 2 along the coronal and sagittal direction.

**Supporting Information Figure S4.** Contains the quantitative maps T1, T2, M0 and T1/T2 of the in-vivo experiment for volunteer 3 along the coronal and sagittal direction.

# Supporting Information Figures

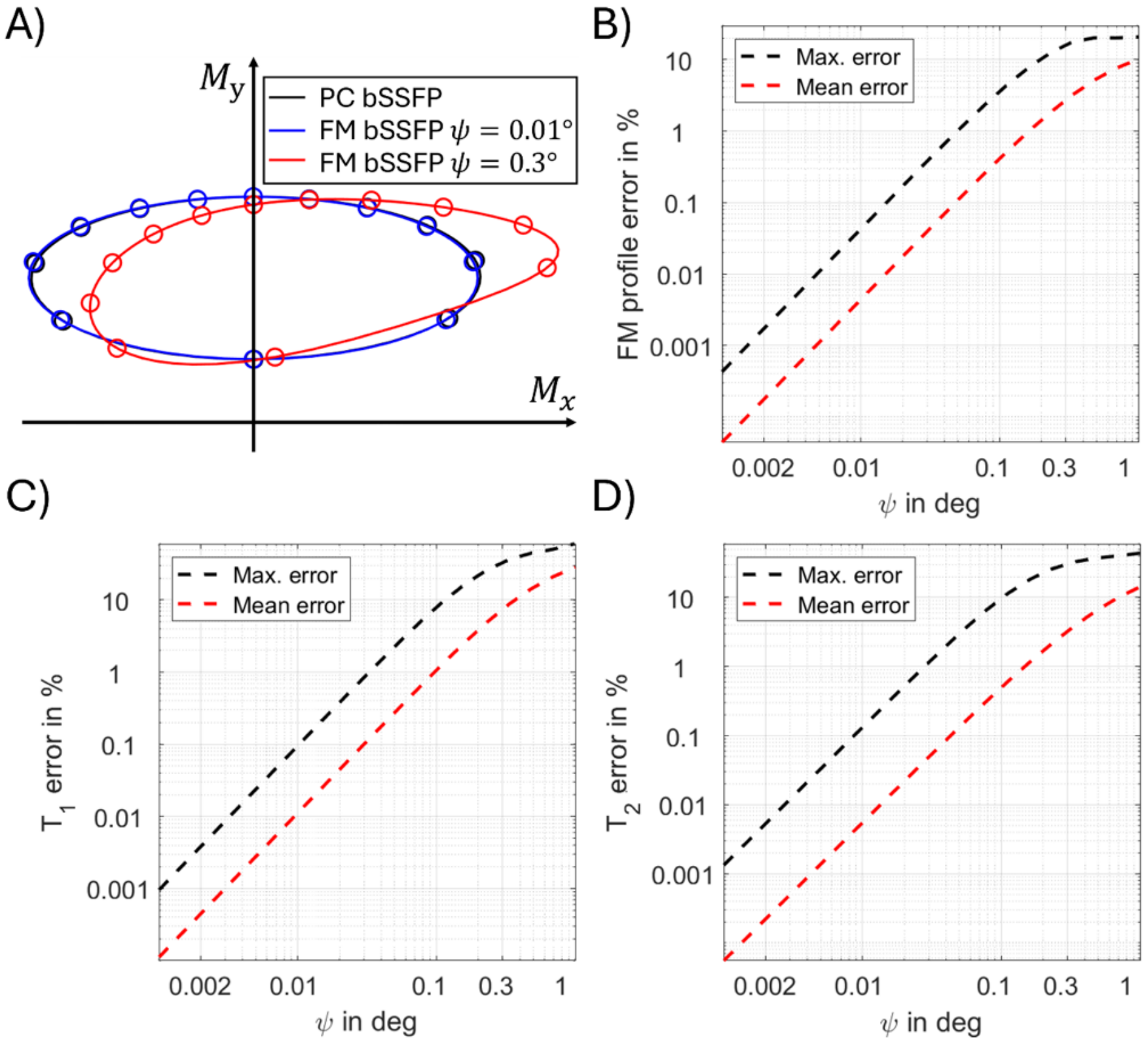

*Figure S1. A) bSSFP profiles (red, blue) obtained via Bloch simulations using different FM phase constants $\psi$. While lower values of $\psi$ agree well with the corresponding phase-cycled bSSFP profile (black), higher values of $\psi$ introduce asymmetries and the FM profile deviates increasingly from the phase cycled bSSFP profile. B-D) Effect of $\psi$ on B) the mean absolute difference of the FM profile to the phase cycled bSSFP profile, C) asymmetry induced $T_2$ quantification errors and D) asymmetry induced $T_1$ quantification errors using ORACLE.*

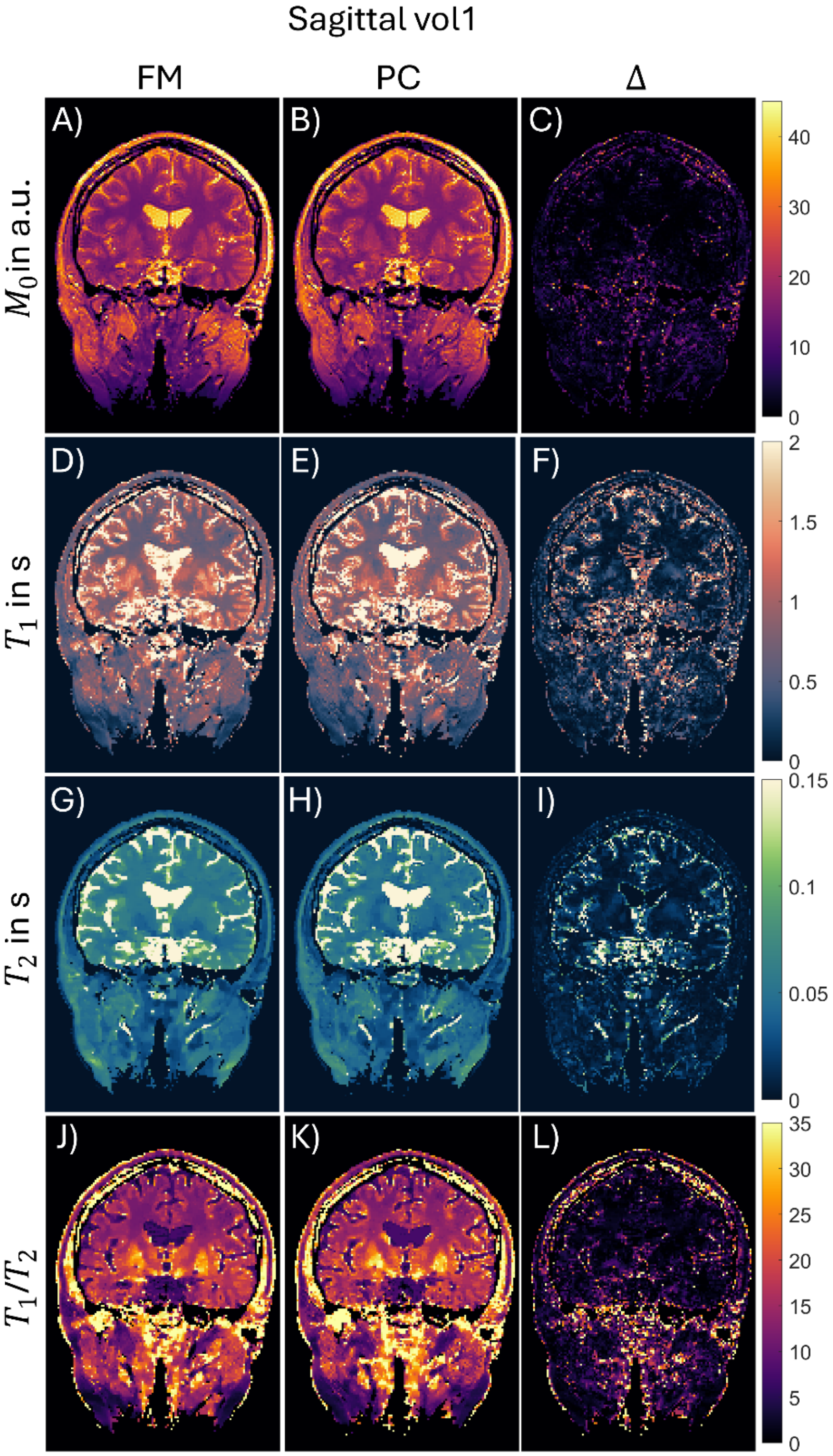

*Figure S2. Comparison between in vivo quantitative maps obtained with frequency modulated (FM) and phase-cycled (PC) bSSFP data for coronal orientation of volunteer 1. A&B) $M_0$ maps, C) the differences of the $M_0$ maps, D&E) $T_1$ maps, F) the differences of the $T_1$ maps, G&H) $T_2$ maps I) the differences of the $T_2$ maps, J&K) $T_1/T_2$ maps, and L) the differences of the $T_1/T_2$ maps.*

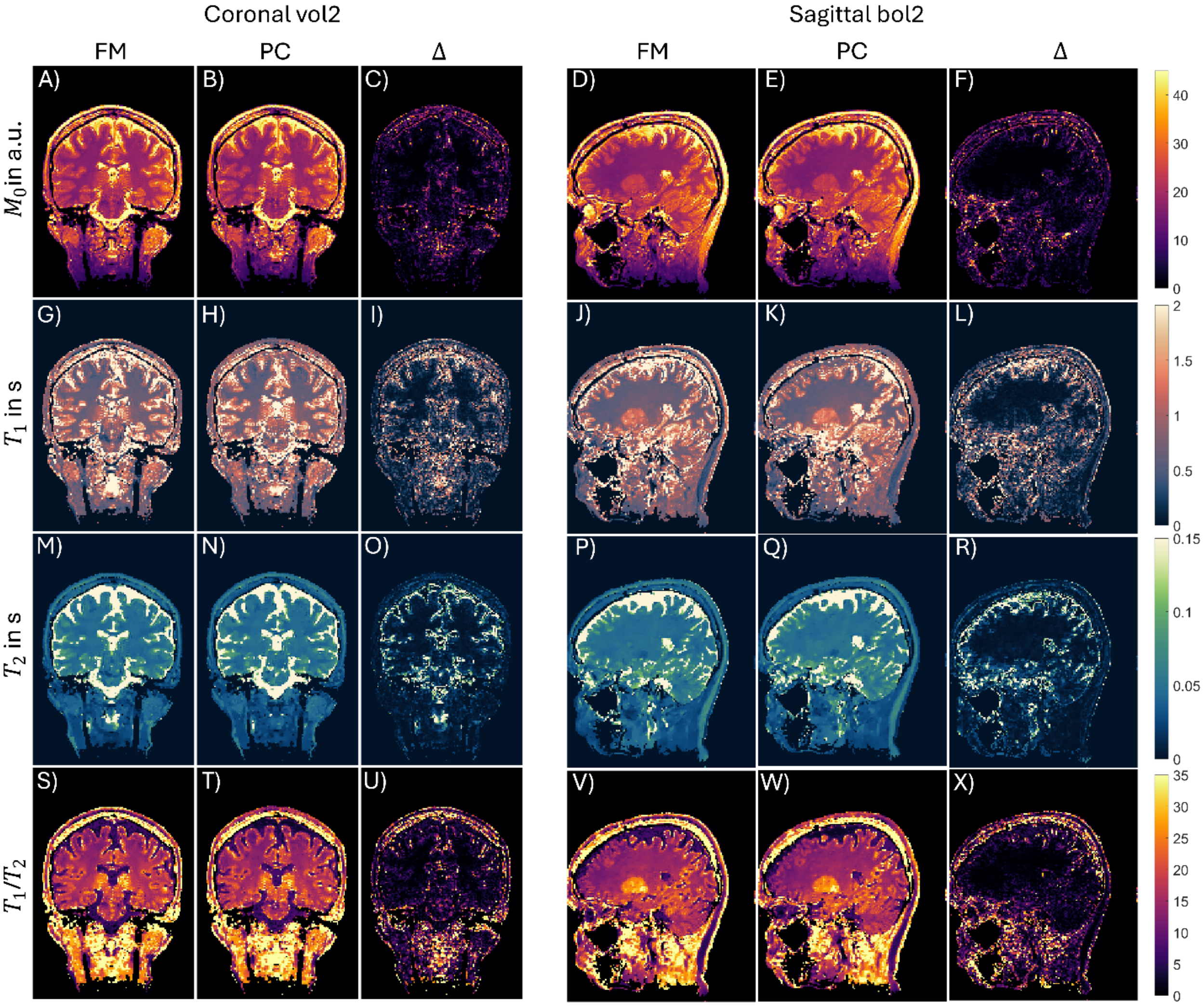

*Figure S3. Comparison between in vivo quantitative maps obtained with frequency modulated (FM) and phase-cycled (PC) bSSFP data for coronal and sagittal orientation of volunteer 2. A&B and D&E) $M_0$ maps, C&F) the differences of the $M_0$ maps, G&H and J&K) $T_1$ maps, I and L) the differences of the $T_1$ maps, M&N and P&Q) $T_2$ maps O and R) the differences of the $T_2$ maps, S&T and V&W) $T_1/T_2$ maps, and U and X) the differences of the $T_1/T_2$ maps.*

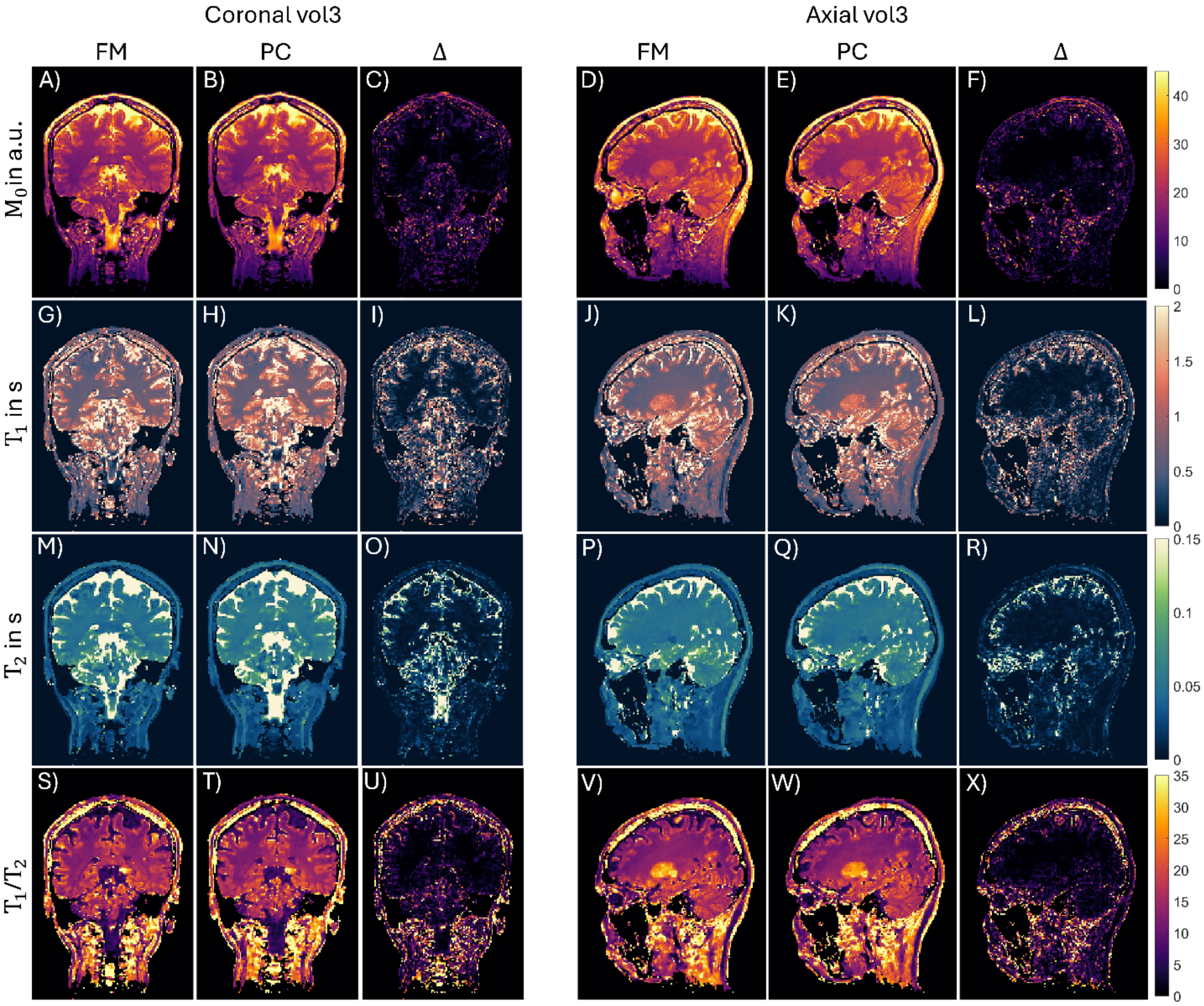

*Figure S4. Comparison between in vivo quantitative maps obtained with frequency modulated (FM) and phase-cycled (PC) bSSFP data for coronal and sagittal orientation of volunteer 3. A&B and D&E) $M_0$ maps, C&F) the differences of the $M_0$ maps, G&H and J&K) $T_1$ maps, I and L) the differences of the $T_1$ maps, M&N and P&Q) $T_2$ maps O and R) the differences of the $T_2$ maps, S&T and V&W) $T_1/T_2$ maps, and U and X) the differences of the $T_1/T_2$ maps.*